\documentclass[12pt,a4paper]{article}
\usepackage[a4paper,left=3cm,right=1.5cm,top=2cm,bottom=2cm,headheight=15pt,headsep=8pt]{geometry}
\usepackage[T1]{fontenc}
\usepackage[utf8]{inputenc}
\usepackage{lmodern}
\usepackage{amsmath,amssymb}
\usepackage{graphicx,float,caption}
\usepackage{fancyhdr}
\usepackage{enumitem}
\usepackage{needspace}
\usepackage[hidelinks]{hyperref}
\hypersetup{
  pdftitle={A New Exactly Solvable Model of a Linear Harmonic Oscillator with Position-Dependent Mass and a Limiting Relation between Laguerre and Hermite Polynomials},
  pdfauthor={Shakir M. Nagiyev, Rashid Hafizov, Sevda Suleymanova, Narmin Nasibova, Mirbaba M. Babayev}
}
\setlist[enumerate]{leftmargin=*,itemsep=3pt,parsep=0pt,topsep=2pt}
\newcommand{\articleheading}[1]{\par\Needspace{4\baselineskip}\vspace{8pt}\noindent{\centering\bfseries #1\par}\vspace{3pt}}
\allowdisplaybreaks[1]
\begin{document}

\begin{center}

\textbf{A New Exactly Solvable Model of a Linear Harmonic Oscillator
with Position-Dependent Mass and a Limiting Relation between Laguerre
and Hermite Polynomials}\par\vspace{8pt}

Shakir M. Nagiyev \textsuperscript{1,2},
Rashid Hafizov\textsuperscript{1}, Sevda Suleymanova\textsuperscript{3},
Narmin Nasibova\textsuperscript{1}, Mirbaba M. Babayev
\textsuperscript{1}\par\vspace{4pt}

\textsuperscript{1}Institute of Physics, Ministry of Science and
Education, H. Javid Avenue, 131, AZ1143\par

Baku, Azerbaijan,\par

\textsuperscript{2}Baku State University, Z. Khalilov str. 33, AZ1148,
Baku, Azerbaijan\par

\textsuperscript{3}Department of Mathematics and Statistics,~Azerbaijan
State University of Economics (UNEC), Baku, Azerbaijan\par

\vspace{6pt}

\href{mailto:shakir.m.nagiyev@gmail.com}{\nolinkurl{shakir.m.nagiyev@gmail.com}},
\href{mailto:mirbabababayev@yahoo.com}{\nolinkurl{mirbabababayev@yahoo.com}},
\href{mailto:rashid.hafizov.01@mail.ru}{\nolinkurl{rashid.hafizov.01@mail.ru}},
\href{mailto:suleymanova.sevda.sh@gmail.com}{\nolinkurl{suleymanova.sevda.sh@gmail.com}},
\href{mailto:n.nesibli88@gmail.com}{\nolinkurl{n.nesibli88@gmail.com}}\par

\end{center}

\textbf{Abstract.}

We constructed a new exactly solvable model of the non-relativistic
quantum linear harmonic oscillator with a position-dependent mass
\(M(x) = m_{0}\exp( - \alpha x)\). For this model, we solved the
Schrödinger equation in the absence and presence of a deformed external
homogeneous field. It is shown that, in both cases, the wave functions
of the bound states are expressed in terms of Laguerre polynomials, and
the corresponding energy spectra are equidistant. It is also
demonstrated that, in the limit \(\alpha \rightarrow 0\) the wave
functions and energy spectra reduce to the corresponding expressions for
the linear harmonic oscillator with the constant mass \(m_{0}\) in the
absence and presence of an external homogeneous field. Furthermore, a
new limit relation is presented, which allows for the reduction of
Laguerre polynomials directly to Hermite polynomials with shifted
argument.

\textbf{Key words}: Laguerre polynomials, Hermite polynomials,
oscillator model, position-dependent mass, deformed external homogeneous
field, limit relation.

\articleheading{1. INTRODUCTION}

Potential models {[}1--5{]} play a key role in the theoretical
description of the physical and chemical properties of composite
microsystems such as molecules and atoms, atomic nuclei and hadrons, and
the motion of microparticles in external potential fields within
nonrelativistic or relativistic quantum mechanics. The study of
potential models amounts to finding solutions to the Schrödinger,
Klein-Gordon, or Dirac quantum wave equations for a specific type of
interaction potentials. Beyond the standard Coulomb and harmonic
oscillator potentials, a wide range of exact and phenomenological
potentials has been extensively studied in the literature, including the
Kratzer {[}6, 7{]}, Morse {[}8, 9{]}, Manning--Rosen {[}10{]},
Pöschl--Teller {[}11, 12{]}, Hulthén {[}13, 14{]}, Woods--Saxon
{[}15{]}, Hartmann {[}16, 17{]}, Hautot {[}18, 19{]}, and Quesne
{[}20{]} potentials, etc. In particular, in a recent paper {[}21{]}, a
new exponential-type potential with a parameter \(\alpha\) was proposed,
which can be referred to as a modified oscillator potential. Based on
this potential a model of the linear harmonic oscillator with the
position-dependent mass

\begin{equation}
M_{0}(x) = \frac{2m_{0}}{e^{\alpha x} + 1}
\tag{1.1}
\end{equation}

was constructed in {[}21{]}. The two limit relations that reduce the
Jacobi polynomials directly to the Hermite polynomials with shifted and
non-shifted arguments were also presented in {[}21{]}\textbf{.} This
model is described by the following potential

\begin{equation}
V_{0}(x) = \frac{M_{0}(x)\omega_{0}^{2}}{2}\left( \frac{e^{\alpha x} - 1}{\alpha} \right)^{2}, \qquad \alpha > 0, \qquad - \infty < x < \infty,
\tag{1.2}
\end{equation}

where the parameter \(\alpha\) is related to the range (to the radius)
of the potential. It should be noted that potential models of dynamical
systems with a position-dependent mass have long attracted the attention
of physicists (see, for example, {[}22 -- 36{]} and the references
therein). This is because such systems find wide application in various
fields of theoretical physics, for example, they are used to explain the
electronic properties of semiconductors {[}24{]}, \textsuperscript{3}He-
clusters {[}25{]}, quantum wells, wires, and dots {[}26, 27{]}.

The purpose of this work is to construct a new exactly solvable model of
the nonrelativistic linear harmonic oscillator with a position-dependent
effective mass \(M(x) = m_{0}\exp( - \alpha x)\). Next, this model is
also considered in the presence of a deformed homogeneous external
field. We prove also a theorem that establishes a limiting relationship
between Laguerre polynomials and Hermite polynomials.

The present work differs substantially from our previous study {[}21{]}
in both the physical model and its mathematical structure. The previous
model was based on the position-dependent mass
\(M_{0}(x) = \frac{2m_{0}}{e^{\alpha x} + 1}\), which led to solutions
expressed in terms of Jacobi polynomials and to a non-equidistant energy
spectrum. In contrast, the present study considers the exponential mass
distribution \(M(x) = m_{0}e^{- \alpha x}\). This choice yields an
exactly solvable oscillator model whose bound-state wave functions are
expressed in terms of Laguerre polynomials and whose energy spectrum is
equidistant. Furthermore, we establish a direct limit relation between
the Laguerre polynomials and the Hermite polynomials with a shifted
argument.

This paper is organized as follows. In Sec. 2, we construct a new model
of the nonrelativistic linear quantum harmonic oscillator with a
position-dependent effective mass. In Sec. 3, we study the same model in
the presence of a deformed homogeneous external field. Sec. 4 is devoted
to calculating the limits of the energy spectrum and wave functions as
\(\alpha \rightarrow 0\). Section 5 presents the main properties of the
Hermite and Laguerre polynomials. In Section 6, a limiting relation is
proved that allows for the direct reduction of orthogonal Laguerre
polynomials to Hermite polynomials with a shifted argument. Section 7 is
the concluding section.

\articleheading{2. A MODEL OF THE LINEAR HARMONIC OSCILLATOR WITH THE
POSITION-DEPENDENT MASS}

The Schrödinger equation for the quantum systems with the
position-dependent mass\(\ M(x)\) in the potential field \(V(x)\) can be
written in the form {[}22{]}

\begin{equation}
\left[- \frac{\hslash^{2}}{2}\partial_{x}\frac{1}{M(x)}\partial_{x} + V(x)\right]\psi(x) = E\psi(x)
\tag{2.1}
\end{equation}

or {[}33 -- 36{]}

\begin{equation}
\left\{ \partial_{x}^{2} - \frac{M^{'}}{M}\partial_{x} + \frac{2M}{\hslash^{2}}\left\lbrack E - V(x) \right\rbrack \right\}\psi(x) = 0.
\tag{2.2}
\end{equation}

We choose the new interaction potential in the form

\begin{equation}
V(x) = \frac{M(x)\omega_{0}^{2}}{2}\left( \frac{e^{\alpha x} - 1}{\alpha} \right)^{2}, \qquad - \infty < x < \infty,
\tag{2.3}
\end{equation}

where \(M(x) = m_{0}\exp( - \alpha x)\). Since potential (2.3) has a
minimum at \(x = 0\), i.e. \(V_{\min} = V(0) = 0\) and
\(\lim_{x \rightarrow \pm \infty}{V(x) = \infty}\), in this case we are
dealing with an infinitely deep potential well (Fig. 1).

\begin{figure}[H]
    \centering
    \includegraphics[width=0.65\textwidth]{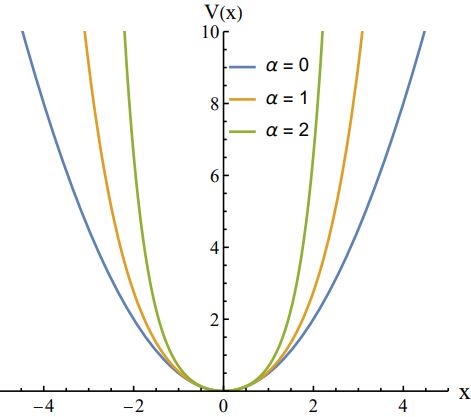}
    \caption*{Figure 1. Exponential-type confined oscillator 
    potential (2.3) for $\alpha=0$, $\alpha=1$, and $\alpha=2$
    ($m_0=\omega_0=\hslash=1$). The potential approaches 
    infinity as $x\rightarrow\pm\infty$.}
    \label{fig:potential1}
\end{figure}

Consequently, the energy of the system will be discrete. In the limit
\(\alpha \rightarrow 0\), this potential coincides with the potential of
the linear harmonic oscillator with constant mass:

\begin{equation}
\lim_{\alpha \rightarrow 0}{V(x) = \frac{m_{0}\omega_{0}^{2}x^{2}}{2}}.
\tag{2.4}
\end{equation}

We also have \(M(0) = m_{0},\)
\(\lim_{\alpha \rightarrow 0}{M(x) = m_{0}}\).

Here we will take into account that in our case
\(M(x) = m_{0}\exp( - \alpha x).\) The boundary conditions for the wave
function are \(\psi( - \infty) = \psi(\infty) = 0.\) In terms of the new
variable \(s = \exp( - \alpha x)\), equation (2.2) is written as

\begin{equation}
\psi^{''}(s) + \frac{\widetilde{\sigma}(s)}{s^{2}}\psi(s) = 0,
\tag{2.5}
\end{equation}

where the following notations are introduced

\begin{equation}
\widetilde{\sigma}(s) = - c_{0}s^{2} + \left( 2c_{0} + \varepsilon \right)s - c_{0},
\tag{2.6}
\end{equation}

\[
\varepsilon = \frac{2m_{0}E}{\hslash^{2}\alpha^{2}}\ , \qquad {\ c}_{0} = \frac{\lambda_{0}^{4}}{\alpha^{4}} , \qquad \lambda_{0} = \sqrt{\frac{m_{0}\omega_{0}}{\hslash}} .
\]

We must find a solution to equation (2.5) with boundary conditions
\(\left. \ s^{- \frac{1}{2}}\psi(s) \right|_{s = 0} = 0\) and
\(\left. \ \psi(s) \right|_{s = \infty} = 0\). Hence, the functions
\(\psi(s)\) are defined in the space of square-integrable functions with
weight \(s^{- 1}\) on the interval \((0, + \infty).\) To solve equation
(2.5), we first find the asymptotics of \(\psi(s\)) as
\(s \rightarrow 0\) and \(s \rightarrow \infty.\)

For small \(s\) the equation (2.5) takes the form of

\begin{equation}
\psi^{''}(s) - \frac{c_{0}}{s^{2}}\psi(s) = 0,
\tag{2.7}
\end{equation}

and for large \(s\) we obtain the equation

\begin{equation}
\psi^{''}(s) - c_{0}\psi(s) = 0.
\tag{2.8}
\end{equation}

From here we find that the desired asymptotics have the following form:
\(\left. \ \psi(s) \right|_{s \rightarrow 0}\ \sim\ s^{A} = e^{- A\alpha x}\)
and
\(\left. \ \psi(s) \right|_{s \rightarrow \infty}\ \sim\ e^{- Bs} = e^{- B\exp( - \alpha x)}\),
where

\begin{equation}
A = \frac{1}{2} + \sqrt{\frac{1}{4} + c_{0}} , \qquad B = \sqrt{c_{0}},
\tag{2.9a}
\end{equation}

or, taking into account (2.6),

\begin{equation}
A = \frac{1}{2} + \sqrt{\frac{1}{4} + \frac{\lambda_{0}^{4}}{\alpha^{4}}} , \qquad B = \frac{\lambda_{0}^{2}}{\alpha^{2}}\ .
\tag{2.9b}
\end{equation}

It is therefore natural to make the substitution

\begin{equation}
\psi(s) = s^{A}e^{- Bs}y(s),
\tag{2.10}
\end{equation}

when equation (2.5) becomes

\begin{equation}
{sy}^{''} + (2A - 2Bs)y^{'} + \lambda y = 0, \qquad \lambda = 2B(B - A) + \varepsilon.
\tag{2.11}
\end{equation}

This equation coincides with the equation for the Laguerre polynomials
\(\overline{y}(x) = L_{n}^{a}(x)\), where \(a > - 1\) and
\(n = 0,\ 1,\ 2,\ 3,\ldots\) {[}37, 38{]}

\begin{equation}
{x\overline{y}}^{''}(x) + (a + 1 - x){\overline{y}}^{'}(x) + n\overline{y}(x) = 0.
\tag{2.12}
\end{equation}

Comparing equation (2.11) with equation (2.12), we find that the
function \(y(s) \equiv y_{n}(x)\) expressed through the Laguerre
polynomials as follows:

\begin{equation}
y \equiv y_{n}(x) = L_{n}^{\sqrt{4\frac{\lambda_{0}^{4}}{\alpha^{4}} + 1}}(2\frac{\lambda_{0}^{2}}{\alpha^{2}}e^{- \alpha x}),
\tag{2.13}
\end{equation}

and the energy levels are expressed by the formula

\begin{equation}
\begin{gathered}
E_{n} = \hslash\omega_{0}\left\lbrack n + \frac{1}{2} + \sqrt{\frac{1}{4} + \frac{\lambda_{0}^{4}}{\alpha^{4}}} - \frac{\lambda_{0}^{2}}{\alpha^{2}} \right\rbrack, \\
n = 0,\ 1,\ 2,\ 3,\ldots
\end{gathered}
\tag{2.14}
\end{equation}

Taking into account (2.10) and (2.13) we can write the explicit form of
the wave functions \(\psi(s) \equiv \psi_{n}(x)\), corresponding to
energy levels (2.14)

\begin{equation}
\begin{gathered}
\psi_{n}(x) = C_{n}e^{- (\sqrt{\frac{\lambda_{0}^{4}}{\alpha^{4}} + \frac{1}{4}} + \frac{1}{2})\alpha x}\,\times \\
\exp\left\lbrack - \frac{\lambda_{0}^{2}}{\alpha^{2}}\exp( - \alpha x) \right\rbrack L_{n}^{\sqrt{4\frac{\lambda_{0}^{4}}{\alpha^{4}} + 1\ }}\left( 2\frac{\lambda_{0}^{2}}{\alpha^{2}}e^{- \alpha x} \right).
\end{gathered}
\tag{2.15}
\end{equation}

Now using the orthogonality condition for the Laguerre polynomials
{[}38{]}

\begin{equation}
\int_{0}^{\infty}{x^{a}e^{- x}\ L_{n}^{a}(x)L_{m}^{a}(x)dx =}\frac{\Gamma(n + a + 1)}{n!}\delta_{nm},
\tag{2.16}
\end{equation}

we find the normalization constant in the form

\begin{equation}
C_{n} = ({\frac{{2\lambda}_{0}^{2}}{\alpha^{2}})}^{\sqrt{\frac{\lambda_{0}^{4}}{\alpha^{4}} + \frac{1}{4}} + \frac{1}{2}}\sqrt{\frac{\alpha n!}{\ \Gamma\left( n + \sqrt{4\frac{\lambda_{0}^{4}}{\alpha^{4}} + 1\ } + 1 \right)}}.
\tag{2.17}
\end{equation}

\articleheading{3. A MODEL OF THE LINEAR HARMONIC OSCILLATOR WITH THE
POSITION-DEPENDENT MASS IN A DEFORMED EXTERNAL HOMOGENEOUS FIELD}

Here we consider the oscillator model (2.1) in a deformed external
homogeneous field \(V_{ext}(x) = g\frac{e^{\alpha x} - 1}{\alpha}\).
This model is described by the Schrödinger equation:

\begin{equation}
\left\{ \partial_{x}^{2} - \frac{M^{'}}{M}\partial_{x} + \frac{2M}{\hslash^{2}}\left\lbrack E^{(g)} - V_{g}(x) \right\rbrack \right\}\psi^{(g)}(x) = 0,
\tag{3.1}
\end{equation}

where the interaction potential is equal to

\begin{equation}
V_{g}(x) = V(x) + V_{ext}(x).
\tag{3.2}
\end{equation}

In the limit as \(\alpha \rightarrow 0\) we have
\(\lim_{\alpha \rightarrow 0}{V_{g}(x) = \frac{m_{0}\omega_{0}^{2}x^{2}}{2}} + gx.\)
In addition, potential (3.2) has a minimum at the point

\begin{equation}
x_{\min} = - \frac{1}{2\alpha}\ln\left( 1 + \frac{2\alpha g}{m_{0}\omega_{0}^{2}} \right)
\tag{3.3}
\end{equation}

with a minimum value

\begin{equation}
\begin{gathered}
V_{g,\min} = \frac{m_{0}\omega_{0}^{2}}{2\alpha^{2}}\left( q + \frac{1}{q} - 2 \right) + \frac{g}{\alpha}(q - 1), \\
q = \left( 1 + \frac{2\alpha g}{m_{0}\omega_{0}^{2}} \right)^{- \frac{1}{2}}.
\end{gathered}
\tag{3.4}
\end{equation}

Thus, for \(g > - \frac{m_{0}\omega_{0}^{2}}{2\alpha}\) we have
\(\lim_{x \rightarrow \pm \infty}{V_{g}(x) = \infty}\), and we are again
dealing with an infinitely deep potential well (Fig. 2).

\begin{figure}[H]
    \centering
    \includegraphics[width=0.65\textwidth]{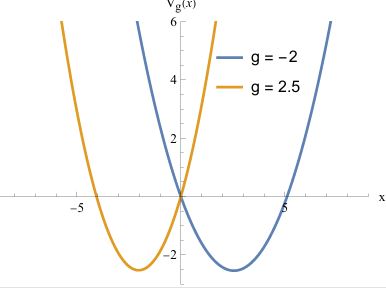}
    \caption*{Figure 2. Exponential-type confined oscillator
    potential (3.2) for $g=-2$ and $g=2.5$
    ($m_0=\omega_0=\hslash=1$, $\alpha=0.1$).
    The potential approaches infinity as
    $x\rightarrow\pm\infty$.}
    \label{fig:potential2}
\end{figure}

From (3.3) it follows that the system under consideration has a discrete
spectrum only when \(g > - \frac{m_{0}\omega_{0}^{2}}{2\alpha}.\) We
find a solution to equation (3.1) with the boundary conditions
\(\psi^{(g)}( - \infty) = \psi^{(g)}(\infty) = 0\). In terms of the
variable \(s = \exp( - \alpha x),\) equation (3.1) is written as

\begin{equation}
{\psi^{(g)}}^{''}(s) + \frac{{\widetilde{\sigma}}_{g}(s)}{s^{2}}\psi^{(g)}(s) = 0,
\tag{3.5}
\end{equation}

where

\[
\nu_{g} = \frac{2m_{0}g}{\hslash^{2}\alpha^{3}} , \qquad \varepsilon = \frac{2m_{0}E^{(g)}}{\hslash^{2}\alpha^{2}}\ , \qquad {\ c}_{0} = \frac{\lambda_{0}^{4}}{\alpha^{4}} ,
\]

\begin{equation}
{\widetilde{\sigma}}_{g}(s) = - c_{0}s^{2} + \left( 2c_{0} + \nu_{g} + \varepsilon \right)s - c_{0} - \nu_{g}.
\tag{3.6}
\end{equation}

We have to find a solution to this equation with boundary conditions
\(\left. \ s^{- \frac{1}{2}}\psi^{(g)}(s) \right|_{s = 0} = 0\) and
\(\left. \ \psi^{(g)}(s) \right|_{s = \infty} = 0.\) Hence, the
functions \(\psi^{(g)}(s)\) are defined in the space of
square-integrable functions with weight \(s^{- 1}\) on the interval
\((0, + \infty).\) To solve equation (3.5) we first find the asymptotics
of \(\psi^{(g)}(s\)) as \(s \rightarrow 0\) and as
\(s \rightarrow \infty.\) For small \(s\), equation (3.5) takes the form

\begin{equation}
{\psi^{(g)}}^{''}(s) - \frac{c_{0} + \nu_{g}}{s^{2}}\psi^{(g)}(s) = 0,
\tag{3.7}
\end{equation}

and for large \(s\) we obtain the equation

\begin{equation}
{\psi^{(g)}}^{''}(s) - c_{0}\psi^{(g)}(s) = 0.
\tag{3.8}
\end{equation}

From here we find that the desired asymptotics have the following form:
\(\left. \ \psi^{(g)}(s) \right|_{s \rightarrow 0}\ \sim\ s^{A_{g}} = e^{- A_{g}\alpha x}\)
and
\(\left. \ \psi^{(g)}(s) \right|_{s \rightarrow \infty}\ \sim\ e^{- Bs} = e^{- B\exp( - \alpha x)}\),
where

\begin{equation}
A_{g} = \frac{1}{2} + \sqrt{\frac{1}{4} + c_{0} + \nu_{g}} , \qquad B = \sqrt{c_{0}},
\tag{3.9a}
\end{equation}

or, taking into account (2.6) and (3.6),

\begin{equation}
A_{g} = \frac{1}{2} + \sqrt{\frac{1}{4} + \frac{\lambda_{0}^{4}}{\alpha^{4}} + \frac{2m_{0}g}{\hslash^{2}\alpha^{3}}} , \qquad B = \frac{\lambda_{0}^{2}}{\alpha^{2}}\ .
\tag{3.9b}
\end{equation}

(Note that the positivity of the quantity \(A_{g}\) follows from the
condition that the wave function \(\psi^{(g)}(s)\) is
square-integrable.) It is therefore natural to make the substitution

\begin{equation}
\psi^{(g)}(s) = s^{A_{g}}e^{- Bs}y_{g}(s),
\tag{3.10}
\end{equation}

when equation (3.5) becomes

\begin{equation}
{sy_{g}}^{''} + \left( 2A_{g} - 2Bs \right){y_{g}}^{'} + \lambda_{g}y_{g} = 0\ , \qquad \lambda_{g} = 2B\left( B - A_{g} \right) + \nu_{g} + \varepsilon.
\tag{3.11}
\end{equation}

The solution to this equation is expressed in terms of Laguerre
polynomials:

\begin{equation}
y_{g}(s) \equiv y_{g,n}(x) = L_{n}^{\sqrt{4\frac{\lambda_{0}^{4}}{\alpha^{4}} + \frac{8m_{0}g}{\hslash^{2}\alpha^{3}} + 1}}(2\frac{\lambda_{0}^{2}}{\alpha^{2}}e^{- \alpha x}),
\tag{3.12}
\end{equation}

and the energy levels are expressed by the formula

\begin{equation}
\begin{gathered}
E_{n}^{(g)} = \hslash\omega_{0}\left\lbrack n + \frac{1}{2} + \sqrt{\frac{1}{4} + \frac{\lambda_{0}^{4}}{\alpha^{4}} + \frac{2m_{0}g}{\hslash^{2}\alpha^{3}}} - \frac{\lambda_{0}^{2}}{\alpha^{2}} - \frac{g}{\hslash\omega_{0}\alpha} \right\rbrack, \\
n = 0,\ 1,\ 2,\ 3,\ldots
\end{gathered}
\tag{3.13}
\end{equation}

Taking into account (3.10) and (3.12) we can write the explicit form of
the wave functions corresponding to the energy levels (3.13) as

\begin{equation}
\begin{gathered}
\psi_{n}^{(g)}(x) = C_{n}^{(g)}e^{- (\sqrt{\frac{\lambda_{0}^{4}}{\alpha^{4}} + \frac{2m_{0}g}{\hslash^{2}\alpha^{3}} + \frac{1}{4}} + \frac{1}{2})\alpha x} \times \\
\times \exp\left\lbrack - \frac{\lambda_{0}^{2}}{\alpha^{2}}\exp( - \alpha x) \right\rbrack L_{n}^{\sqrt{4\frac{\lambda_{0}^{4}}{\alpha^{4}} + \frac{8m_{0}g}{\hslash^{2}\alpha^{3}} + 1\ }}\left( 2\frac{\lambda_{0}^{2}}{\alpha^{2}}e^{- \alpha x} \right),
\end{gathered}
\tag{3.14}
\end{equation}

where
\(C_{n}^{(g)} = ({2\frac{\lambda_{0}^{2}}{\alpha^{2}})}^{A_{g}}\sqrt{\frac{\alpha n!}{\Gamma\left( n + 2A_{g} \right)}}\)
or

\begin{equation}
C_{n}^{(g)} = ({\frac{{2\lambda}_{0}^{2}}{\alpha^{2}})}^{\sqrt{\frac{\lambda_{0}^{4}}{\alpha^{4}} + \frac{2m_{0}g}{\hslash^{2}\alpha^{3}} + \frac{1}{4}} + \frac{1}{2}}\sqrt{\frac{\alpha n!}{\ \Gamma\left( n + \sqrt{4\frac{\lambda_{0}^{4}}{\alpha^{4}} + \frac{8m_{0}g}{\hslash^{2}\alpha^{3}} + 1\ } + 1 \right)}}.
\tag{3.15}
\end{equation}

\articleheading{4. \textbf{LIMITS AS} \(\mathbf{\alpha}\mathbf{\rightarrow}\mathbf{0}\)}

It can be shown that the limits of energies (2.14), (3.13) and wave
functions (2.15), (3.14) as \(\alpha \rightarrow 0\) coincide with the
corresponding formulas for a linear harmonic oscillator. Thus we can
write

\begin{equation}
\begin{gathered}
{\lim_{\alpha \rightarrow 0}E_{n}}{= \hslash\omega_{0}\left( n + \frac{1}{2} \right)} \\
\text{and }\lim_{\alpha \rightarrow 0}E_{n}^{(g)} = \hslash\omega_{0}\left( n + \frac{1}{2} \right) - \frac{g^{2}}{2m_{0}\omega_{0}^{2}}\ .
\end{gathered}
\tag{4.1}
\end{equation}

Similarly, for wave functions, we have the following limiting formulas

\begin{equation}
\lim_{\alpha \rightarrow 0}\psi_{n}(x) = {C_{n}^{osc}e}^{- \frac{1}{2}\lambda_{0}^{2}x^{2}}H_{n}(\lambda_{0}x),
\tag{4.2a}
\end{equation}

\begin{equation}
\lim_{\alpha \rightarrow 0}\psi_{n}^{(g)}(x) = {C_{n}^{osc}e}^{- \frac{1}{2}\lambda_{0}^{2}\left( x + x_{0} \right)^{2}}H_{n}\left( \lambda_{0}\left( x + x_{0} \right) \right),
\tag{4.2b}
\end{equation}

where \(H_{n}(x)\) are the Hermite polynomials,
\(x_{0} = \frac{g}{m_{0}\omega_{0}^{2}}\), and the normalization
constant is equal to

\begin{equation}
C_{n}^{osc}{= \frac{1}{\sqrt{2^{n}n!}}(\frac{\lambda_{0}^{2}}{\pi})}^{\frac{1}{4}} .
\tag{4.3}
\end{equation}

Limits (4.1) are obvious. Now it suffices to prove the limit (4.2b) for
the wave function (3.14). To do this, we represent it in symbolic form

\begin{equation}
\psi_{n}^{(g)}(x) = C_{n}^{(g)}F_{1}F_{2}L_{n}
\tag{4.4}
\end{equation}

and apply the following approximate (\textbar{}\(x\)\textbar{}
\textless\textless{} 1) and asymptotic
(\textbar{}\(z\)\textbar{}\(\rightarrow \infty\)) formulae:

\begin{equation}
\begin{gathered}
\sqrt{1 + x} \cong 1 + \frac{1}{2}x - \frac{1}{8}x^{2}, \\
\ln(1 + x) \cong x - \frac{1}{2}x^{2}, \\
\Gamma(z + 1) \cong \sqrt{2\pi z}e^{z\ln z - z},
\end{gathered}
\tag{4.5}
\end{equation}

where

\begin{equation}
F_{1} = e^{{- A}_{g}\alpha x}, \qquad F_{2} = e^{- \nu e^{- \alpha x}}, \qquad L_{n} = L_{n}^{2A_{g} - 1}\left( {2\nu e}^{- \alpha x} \right).
\tag{4.6}
\end{equation}

For convenience, we have introduced here a new parameter
\(\nu = B = \frac{\lambda_{0}^{2}}{\alpha^{2}.}\) We also introduce the
dimensionless quantities \(\xi = \lambda_{0}x\) and
\(\xi_{0} = \lambda_{0}x_{0}\). Then we will have

\begin{equation}
\begin{gathered}
\alpha = \frac{\lambda_{0}}{\sqrt{\nu}}\ , \\
A_{g} = \frac{1}{2} + \sqrt{\nu^{2} + 2\xi_{0}\nu\sqrt{\nu} + \frac{1}{4}}, \\
\xi_{0} = \lambda_{0}x_{0}.
\end{gathered}
\tag{4.7}
\end{equation}

Now, using formulas (4.5), it is easy to show that as
\(\nu \rightarrow \infty\), we can write the following asymptotic
relations

\begin{equation}
\begin{gathered}
{2A}_{g} \cong 2\nu + 2\xi_{0}\sqrt{\nu} - \xi_{0}^{2} + 1, \\
\Gamma\left( n + 2A_{g} \right) \cong \sqrt{4\pi\nu}({2\nu)}^{n + 2\nu + 2\xi_{0}\sqrt{\nu} - \xi_{0}^{2}}e^{- 2\nu + \xi_{0}^{2}}.
\end{gathered}
\tag{4.8}
\end{equation}

Therefore, as \(\nu \rightarrow \infty\) we have

\begin{equation}
C_{n}^{(g)} \cong C_{n}^{osc} \bullet n!\nu^{- \frac{n}{2}} \bullet e^{\nu - \frac{1}{2}\xi_{0}^{2}}.
\tag{4.9a}
\end{equation}

Now, let's explore the asymptotical behavior of \(F_{1}\) and \(F_{2}:\)

\begin{equation}
F_{1} \cong e^{- \xi\sqrt{\nu} - \xi\xi_{0}} \qquad F_{2} \cong e^{- \nu + \xi\sqrt{\nu} - \frac{1}{2}\xi^{2}}.
\tag{4.9b}
\end{equation}

Combining now together (4.4) and (4.9) one obtains

\begin{equation}
\begin{gathered}
\lim_{\nu \rightarrow \infty}\psi_{n}^{(g)}(x){= \lim_{\nu \rightarrow \infty}C}_{n}^{(g)}F_{1}F_{2}L_{n} \\
= C_{n}^{osc} \bullet e^{- \frac{1}{2}{(\xi + \xi_{0})}^{2}} \bullet Z_{n},
\end{gathered}
\tag{4.10}
\end{equation}

where

\begin{equation}
Z_{n} = {\lim_{\nu \rightarrow \infty}n!\nu^{- \frac{n}{2}}}L_{n}^{2\nu + 2\xi_{0}\sqrt{\nu} - \xi_{0}^{2}}\left( 2\nu e^{\frac{- \xi}{\sqrt{\nu}}} \right).
\tag{4.11}
\end{equation}

The calculation of limit (4.11) is based on the theorem that establishes
a relationship between the Laguerre and Hermite polynomials with shifted
argument. This theorem is proved in the following sections (note that
the term \(- \xi_{0}^{2}\) does not affect the limit (4.11)).

\articleheading{5. \textbf{BASIC PROPERTIES OF HERMITE AND LAGUERRE POLYNOMIALS}}

In this section we give the basic formulas for the Hermite and Laguerre
polynomials. These formulas are well known {[}37, 38{]}. However, we
give them here for future reference.

The Hermite polynomials are defined in terms of the \({}_{2}F_{0}\)
hypergeometric functions as follows

\begin{equation}
\begin{gathered}
H_{n}(x) = (2x)^{n}\,{}_{2}{F_{0}\left( \begin{matrix} - \frac{n}{2}, - \frac{n - 1}{2} \\ - \end{matrix}; - \frac{1}{x^{2}} \right),} \\
n = 0,\ 1,\ 2,\ 3,\ldots
\end{gathered}
\tag{5.1}
\end{equation}

They are exact solutions of the following second-order ordinary
differential equation

\begin{equation}
y''(x) - 2xy'(x) + 2ny(x) = 0,\qquad \ y(x) = H_{n}(x).
\tag{5.2}
\end{equation}

The orthogonality condition for Hermite polynomials is

\begin{equation}
\int_{- \infty}^{\infty}{e^{- x^{2}}H_{m}(x)H_{n}(x)dx} = d_{n}^{2}\delta_{mn},\ \ d_{n}^{2} = 2^{n}n!\sqrt{\pi}.
\tag{5.3}
\end{equation}

The recurrence relation for them is determined by the formula

\begin{equation}
H_{n + 1}(x) = 2xH_{n}(x) - 2nH_{n - 1}(x),
\tag{5.4}
\end{equation}

The Laguerre polynomials are defined in terms of \({}_{1}F_{1}\)
hypergeometric functions, i.e.

\begin{equation}
\begin{gathered}
L_{n}^{a}(x) = \frac{(a + 1)_{n}}{n!}\,{}_{1}{F_{1}\left( \begin{matrix} - n \\ a + 1 \end{matrix};x \right),} \\
n = 0,\ 1,\ 2,\ 3,\ldots
\end{gathered}
\tag{5.5}
\end{equation}

They satisfy the following recurrence relations

\begin{equation}
\begin{gathered}
L_{n + 1}^{a}(x) = C_{n}(a,x)L_{n}^{a}(x) - D_{n}(a)L_{n - 1}^{a}(x), \\
C_{n}(a,x) = \frac{2n + a + 1 - x}{n + 1}\ , \\
D_{n}(a) = \frac{n + a}{n + 1} .
\end{gathered}
\tag{5.6}
\end{equation}

\articleheading{6. \textbf{DIRECT LIMIT RELATION BETWEEN LAGUERRE AND HERMITE
  POLYNOMIALS}}

\textbf{Theorem:} (Limit relation from \(L_{n}^{a}(x)\) to
\(H_{n}\left( x + x_{0} \right)\)). The Hermite polynomials
\(H_{n}\left( x + x_{0} \right)\) are obtained from Laguerre polynomials
\(L_{n}^{a}(x)\), if you make substitutions
\(x \rightarrow 2\nu e^{\frac{- x}{\sqrt{\nu}}}\) ,
\(a \rightarrow 2\nu + 2\sqrt{\nu}x_{0}\) , and then go to the limit
\(\nu \rightarrow \infty,\) in accordance with the following relation:

\begin{equation}
\begin{gathered}
{\lim_{\nu \rightarrow \infty}n!\nu^{- \frac{n}{2}}}L_{n}^{2\nu + 2\sqrt{\nu}x_{0}}\left( 2\nu e^{\frac{- x}{\sqrt{\nu}}} \right) = H_{n}\left( x + x_{0} \right), \\
n = 0,\ 1,\ 2,\ 3,\ldots
\end{gathered}
\tag{6.1}
\end{equation}

\textbf{Proof.} We will prove relation (6.1) by mathematical induction.
To do this, we first write down explicitly the Laguerre polynomials for
the first few values \hspace{0pt}\hspace{0pt}of \(n = 0,\ 1,\ 2\):

\begin{equation}
\begin{gathered}
L_{0}^{a}(z) = 1,\qquad \ L_{1}^{a}(z) = a + 1 - z, \\
L_{2}^{a}(z) = \frac{1}{2}\left\lbrack (1 + a - z)(3 + a - z) - 1 - a \right\rbrack.
\end{gathered}
\tag{6.2}
\end{equation}

Since \(L_{0}^{a}(x) =\) \(H_{0}(x) = 1,\) the case \(n = 0\) is
trivial. Using the expressions (6.2), we directly obtain that for
\(n = 1\) and \(n = 2\) the relation (6.1) is true:

\begin{equation}
\begin{gathered}
{\lim_{\nu \rightarrow \infty}\nu^{- \frac{1}{2}}}L_{1}^{2\nu + 2\sqrt{\nu}x_{0}}\left( 2\nu e^{\frac{- x}{\sqrt{\nu}}} \right) = 2(x + x_{0}) = H_{1}\left( x + x_{0} \right), \\
{\lim_{\nu \rightarrow \infty}2!\nu^{- 1}}L_{2}^{2\nu + 2\sqrt{\nu}x_{0}}\left( 2\nu e^{\frac{- x}{\sqrt{\nu}}} \right) = 4({{x + x_{0})}^{2} - 2 = H}_{2}\left( \ x + x_{0} \right).
\end{gathered}
\tag{6.3}
\end{equation}

Now we prove that relation (6.1), which is valid in the cases \(n = 1\)
and \(n = 2\), also holds for an arbitrary \(n > 2\). To do this, assume
that equality (6.1) holds for the polynomials
\(L_{n}^{2\nu + 2\sqrt{\nu}x_{0}}(2\nu e^{\frac{- x}{\sqrt{\nu}}})\) and
\(L_{n - 1}^{2\nu + 2\sqrt{\nu}x_{0}}(2\nu e^{\frac{- x}{\sqrt{\nu}}})\)
for some \(n\). Then it also holds for
\(L_{n + 1}^{2\nu + 2\sqrt{\nu}x_{0}}(2\nu e^{\frac{- x}{\sqrt{\nu}}})\)
. Indeed, we multiply both sides of the recurrence relation (5.6) for
the Laguerre polynomials by \({(n + 1)!\nu}^{- (n + 1)/2}\). Then we
pass to the limit \(\nu \rightarrow \infty\) and from here we obtain
recurrence relations for the Hermite polynomials (5.4). Thus, we have

\begin{equation}
{\lim_{\nu \rightarrow \infty}(n + 1)!\nu^{- \frac{n + 1}{2}}}L_{n + 1}^{2\nu + 2\sqrt{\nu}x_{0}}\left( 2\nu e^{\frac{- x}{\sqrt{\nu}}} \right) = \qquad \overline{C}\left( x + x_{0} \right)H_{n}(x + x_{0}) - {\overline{D}}_{n}H_{n - 1}\left( x + x_{0} \right).
\tag{6.4}
\end{equation}

Because

\begin{equation}
\begin{gathered}
{\overline{C}\left( x + x_{0} \right) = \lim_{\nu \rightarrow \infty}(n + 1)\nu^{- \frac{1}{2}}}C_{n}\left( 2\nu + 2\sqrt{\nu}x_{0};2\nu e^{\frac{- x}{\sqrt{\nu}}} \right) = 2(x + x_{0}), \\
{{\overline{D}}_{n} = \lim_{\nu \rightarrow \infty}n(n + 1)\nu^{- 1}}D_{n}\left( 2\nu + 2\sqrt{\nu}x_{0} \right) = 2n,
\end{gathered}
\tag{6.5}
\end{equation}

then we get

\begin{equation}
\begin{gathered}
{\lim_{\nu \rightarrow \infty}(n + 1)!\nu^{- \frac{n + 1}{2}}}L_{n + 1}^{2\nu + 2\sqrt{\nu}x_{0}}\left( 2\nu e^{\frac{- x}{\sqrt{\nu}}} \right) \\
= 2(x + x_{0})H_{n}\left( x + x_{0} \right) - 2nH_{n - 1}\left( x + x_{0} \right).
\end{gathered}
\tag{6.6}
\end{equation}

Therefore, taking into account (5.4), we have the equality

\begin{equation}
{\lim_{\nu \rightarrow \infty}(n + 1)!\nu^{- \frac{n + 1}{2}}}L_{n + 1}^{2\nu + 2\sqrt{\nu}x_{0}}\left( 2\nu e^{\frac{- x}{\sqrt{\nu}}} \right) = H_{n + 1}\left( x + x_{0} \right).
\tag{6.7}
\end{equation}

This completes the proof of Theorem (compare with {[}39{]}).

\textbf{Corollary to the theorem}. In the special case when
\(x_{0} = 0\), it follows from the formula (6.1) that

\begin{equation}
\ {\lim_{\nu \rightarrow \infty}n!\nu^{- \frac{n}{2}}}L_{n}^{2\nu}\left( 2\nu e^{\frac{- x}{\sqrt{\nu}}} \right) = H_{n}(x).
\tag{6.8}
\end{equation}

If we now take into account the equality
\(H_{n}( - x) = {( - 1)}^{n}H_{n}(x)\) {[}37{]} and the asymptotic
formula \(2\nu e^{\frac{- x}{\sqrt{\nu}}} \cong 2\nu - 2\sqrt{\nu}x\),
then relation (6.8) coincides with formula (9.12.13) in {[}38{]}.

Thus, formula (6.1) is a generalization of the limit formula (9.12.13)
in {[}38{]} to the case of a shifted argument.

\articleheading{7. \textbf{CONCLUSION}}

In this paper, we introduced and analyzed a new confining potential of
the form (2.3), which acts as an infinite potential well for
one-dimensional quantum systems. This potential can be interpreted as a
modified oscillator potential, as it includes anharmonic terms. In the
limit \(\alpha\  \rightarrow \ 0\), these anharmonic terms vanish. Based
on this new potential, and within the framework of non-relativistic
quantum mechanics, we construct a new model of a linear harmonic
oscillator with a position-dependent mass
\(M(x) = m_{0}\exp( - \alpha x)\). For this model, we derive the energy
spectrum and wave functions, both in the presence and absence of a
deformed external homogeneous field. The wave functions are expressed
explicitly in terms of Laguerre polynomials. Both the energy spectrum
and the wave functions exhibit the correct limiting behavior as
\(\alpha\  \rightarrow \ 0\). Furthermore, we proved a limiting theorem
that directly maps Laguerre polynomials to Hermite polynomials with a
shifted argument, generalizing the standard unshifted limit relation. We
also propose an extension of this potential to three dimensions

\begin{equation}
V(r) = \frac{M(r)\omega_{0}^{2}}{2}\left( \frac{e^{\alpha r} - 1}{\alpha} \right)^{2} = \frac{2m_{0}\omega_{0}^{2}}{\alpha^{2}}\sinh^{2}\frac{\alpha r}{2}, \qquad 0 < r < \infty,
\tag{7.1}
\end{equation}

which enables the construction of a more realistic model for systems
whose properties are typically described using a harmonic oscillator
potential, where \(M(r) = m_{0}\exp( - \alpha r).\) This potential is of
particular interest because its functional form incorporates anharmonic
contributions beyond the conventional harmonic-oscillator interaction.
For example:

\begin{equation}
V(r) = m_{0}\omega_{0}^{2}(\frac{r^{2}}{2!} + \frac{\alpha^{2}r^{4}}{4!} + \frac{\alpha^{4}r^{6}}{6!} + \ldots)
\tag{7.2}
\end{equation}

This potential may provide a useful framework for investigating the
rotational-vibrational energy spectra of various diatomic molecules.

It should also be noted that the potential under consideration may find
application in atomic and molecular physics, nuclear and hadron physics,
quantum chemistry, and low-dimensional condensed matter systems.

\textbf{References}

\begingroup\interlinepenalty=10000
\begin{enumerate}
\def\labelenumi{\arabic{enumi}.}
\item
  L.D. Landau and E.M. Lifshitz, Quantum Mechanics, 3rd edn. (Pergamon
  Press, New York, 1979).
\item
  A.S. Davydov, Quantum Mechanics, (Pergamon Press, 1965).
\item
  W. Greiner, Relativistic Quantum Mechanics, 3rd edn. (Springer,
  Berlin, 2000).
\item
  S. Flügge, Practical Quantum Mechanics, (Springer, New York, 1974).
\item
  S.-H. Dong, Factorization Method in Quantum Mechanics, (Springer,
  Dordrecht, 2007).
\item
  Y.F. Cheng, T.Q. Dai\textbf{,} Exact solution of the Schrödinger
  equation for the modified Kratzer potential plus a ring-shaped
  potential by the Nikiforov--Uvarov method. Phys. Scr., \textbf{75} (3)
  (2007) 274 -- 277.
\item
  R. Sever, C. Tezcan, Exact solution of Schrödinger equation for
  modified Kratzer\textquotesingle s molecular potential with the
  position-dependent mass. Int. J. Mod. Phys.E, \textbf{17}(7) (2008)
  1327--1334.
\item
  G. Chen, The exact solutions of the Schrödinger equation with the
  Morse potential via Laplace transforms, Phys. Lett. A \textbf{326}
  (2004) 55 -- 57.
\item
  O. Bayrak, I. Boztosun, Arbitrary \(l\)- state solutions of the
  rotating Morse potential by the asymptotic iteration method, J. Phys.
  A: Math. Gen. \textbf{39} (2006) 6955--6963.
\item
  S.H. Dong, J. García-Ravelo, Exact solutions of the s-wave Schrödinger
  equation with Manning--Rosen potential, Phys. Scr. \textbf{75} (2007)
  307 -- 309.
\item
  Y. You, F.L. Lu, D.Sh. Sun, C.Y. Chen, Sh.H. Dong, Solutions of the
  Second Pöschl--Teller Potential Solved by an Improved Scheme to the
  Centrifugal Term, Few-Body Syst \textbf{54} (2013) 2125--2132, DOI
  10.1007/s00601-013-0725-y
\item
  G.F. Wei, Sh.H. Dong, The spin symmetry for deformed generalized
  Pöschl--Teller potential, Phys. Lett. A \textbf{373} (2009)
  2428--2431.
\item
  A.N. Ikot, L.E Akpabio, E.J. Uwah, Bound state solution of the
  Klein--Gordon equation with Hulthen potential, Electron. J.Theor.
  Phys\emph{.} \textbf{8} (25) (2011) 225 -- 232.
\item
  O. Bayrak, G. Koçak, I. Boztosun, Any l-state solutions of the Hulthén
  potential by the asymptotic iteration method, J. Phys. A: Math. Gen,
  \textbf{39} (2006) 11521 -- 11528.
\item
  J.Y. Guo, Z.Q. Sheng, Solution of the Dirac equation for the
  Woods--Saxon potential with spin and pseudospin symmetry, Phys. Lett.
  A \textbf{338} (2005) 90--96.
\item
  M. Kibler, P. Winternitz, Dynamical invariance algebra of the Hartmann
  potential, J. Phys. A: Math. Gen. \textbf{20} (1987) 4097 -- 4108.
\item
  M. Aktaş¸ R. Sever, Exact solution of Schrödinger equation with
  deformed ring-shaped potential, J. Math. Chem. \textbf{37} (2005) 139
  -- 148.
\item
  A. Hautot, Exact motion in noncentral electric fields, J. Math. Phys.
  \textbf{14} (1973) 1320--1327.
\item
  V.V. Dodonov, I.A. Malkin, V.I. Manko, Excitations of a Nonstationary
  Asymmetrical Singular Oscillator, Il Nuovo Cimento, \textbf{24} B
  (1974) 46 -56.
\item
  C. Quesne, A new ring-shaped potential and its dynamical invariance
  algebra, J. Phys. A: Math. Gen. \textbf{21} (1988) 3093-3103.
\item
  Sh.M. Nagiyev, A new model of the linear harmonic oscillator with the
  position-dependent mass and two direct limits relating Jacobi
  polynomials to Hermite polynomials, J. Math. Phys. \textbf{67} (2026)
  062102; doi: 10.1063/5.0285220
\item
  D.J. BenDaniel, C.B. Duke, Space-charge effects on electron tunneling,
  Phys. Rev., \textbf{152}:2 (1966) 683--692.
\item
  N. Amir, S. Iqbal, Algebraic solutions of shape-invariant
  position-dependent effective mass systems, J. Math. Phys.,
  \textbf{57}:6 (2016) 062105.
\item
  G. Bastard, Wave Mechanics Applied to Semiconductor Heterostructure,
  (Les Editions de Physique, Les Ulis Cedex, France, 1988).
\item
  M. Barranco, M. Pi, S.M. Gatica, E.S. Hernandez, J. Navarro, Structure
  and energetics of mixed \textsuperscript{4}He--\textsuperscript{3}He
  drops, Phys. Rev. B, \textbf{56}:14 (1997) 8997--9003.
\item
  P. Harrison, Quantum Wells, Wires and Dots, (John Wiley and Sons, New
  York, 2000).
\item
  S.H. Dong, M. Lozada-Cassou, Exact solutions of the Schrödinger
  equation with the position-dependent mass for a hard-core potential,
  Phys. Lett. A, \textbf{337}:4--6 (2005) 313--320.
\item
  B. Roy, Lie algebraic approach to singular oscillator with a
  position-dependent mass, Europhys. Lett., \textbf{72}:1 (2005) 1--6.
\item
  J. Yu, S.-H. Dong, Exactly solvable potentials for the Schrödinger
  equation with spatially dependent mass, Phys. Lett. A, \textbf{325}
  (2004) 194--198.
\item
  J.R.F. Lima, M. Vieira, C. Furtado, F. Moraes, C. Filgueiras, Yet
  another position-dependent mass quantum model, J. Math. Phys.,
  \textbf{53}:7 (2012) 072101.
\item
  C. Quesne, Comment on `Exact solution of the position-dependent
  effective mass and angular frequency Schrödinger equation: harmonic
  oscillator model with quantized confinement parameter'. J. Phys. A:
  Math. Theor. \textbf{54} (2021) 368001.
\item
  C. Quesne, Semi-infinite quantum wells in a position-dependent mass
  background, Quantum Stud.:Math. Found. \textbf{10} (2023) 237-244.
\item
  E.I. Jafarov, Sh.M. Nagiyev, A.M. Jafarova, Quantum-mechanical
  explicit solution for the confined harmonic oscillator model with the
  von Roos kinetic energy operator. Rep. Math. Phys. \textbf{86} (2020)
  25 -- 37.
\item
  E.I. Jafarov, Sh.M. Nagiyev, R. Oste, J. Van der Jeugt, Exact solution
  of the position-dependent effective mass and angular frequency
  Schrödinger equation: harmonic oscillator model with quantized
  confinement parameter. J. Phys. A: Math. Theor. \textbf{53} (2020)
  485301.
\item
  E.I. Jafarov, Sh.M. Nagiyev, Effective mass of the discrete values as
  a hidden feature of the one-dimensional harmonic oscillator model:
  Exact solution of the Schrödinger equation with a mass varying by
  position. Mod. Phys. Lett. A \textbf{36} (2021) 2150206.
\item
  E.I. Jafarov, J. Van der Jeugt, Exact solution of the semiconfined
  harmonic oscillator model with a position-dependent effective mass.
  Eur. Phys. J. Plus \textbf{136} (2021) 758.
\item
  H. Bateman and A. Erdelyi, Higher Transcendental Functions, Vol. 2,
  McGraw-Hill, New York--Toronto--London (1953).
\item
  R.Koekoek, P.A. Lesky, R. F. Swarttouw, Hypergeometric Orthogonal
  Polynomials and Their q-Analogues, Springer, Berlin, Heidelberg
  (2010).
\item
  Sh.M. Nagiyev, On two direct limits relating pseudo-Jacobi polynomials
  to Hermite polynomials and the pseudo-Jacobi oscillator in a
  homogeneous gravitational field. Theor. Math. Phys. \textbf{210}
  (2022) 121 -- 134.
\end{enumerate}
\endgroup

\end{document}